\documentclass[aps,prd, nofootinbib,preprintnumbers]{revtex4}
\usepackage{amsmath,amsfonts,amssymb,graphicx,graphics,color, hyperref}
\usepackage[utf8]{inputenc}
\usepackage{pifont}
\usepackage{natbib}
\usepackage{dsfont}
\usepackage{subfigure,epsfig,epstopdf}
\usepackage{bm}
\usepackage{enumerate}

\providecommand{\U}[1]{\protect\rule{.1in}{.1in}}
\newcommand{\be}{\begin{equation}}
\newcommand{\ee}{\end{equation}}
\newcommand{\bea}{\begin{eqnarray}}
\newcommand{\eea}{\end{eqnarray}}

\usepackage{comment}

\begin{document}
\title{Exact chiral nuclear waffle phase in dense QCD}
\author{Fabrizio Canfora}
\email{fabrizio.canfora@uss.cl}
\affiliation{Centro de Estudios Cient\'ificos (CECs), Casilla 1469, Valdivia, Chile,}
\affiliation{Facultad de Ingenier\'ia, Universidad San Sebasti\'an, sede Valdivia, General
Lagos 1163, Valdivia 5110693, Chile.}
\author{Marcela Lagos}
\email{marcela.lagos@uss.cl}
\affiliation{Universidad San Sebasti\'an, Avenida del C\'ondor 720, Santiago, Chile.}
\author{Aldo Vera}
\email{aldo.vera@umayor.cl}
\affiliation{N\'ucleo de Matem\'atica, F\'isica y Estad\'istica, Universidad Mayor, Avenida Manuel Montt 367, Santiago, Chile, and Centro Multidisciplinario de F\'isica, Vicerrector\'ia de Investigaci\'on,
Universidad Mayor, Camino La Pir\'amide 5750, Santiago, Chile.}

\begin{abstract}
We construct the first analytic examples of the baryonic waffle phase in Chiral Perturbation Theory. With an Euler-angle ansatz in the $SU(2)$ Non-Linear Sigma Model at finite baryon density, the field equations reduce to a first-order BPS system. A holomorphic superfluid wave function sets the transverse profile, forming a layer with localized density minima whose vorticity fixes the baryon charge. Solvability persists under an isospin chemical potential and electric field, while subleading chiral terms lift the waffle-lasagna degeneracy, enabling agreement with nuclear pasta simulations.
\end{abstract}

\maketitle

\newpage

\section{Introduction} \label{Sec.I}

Understanding the formation of inhomogeneous condensates in the low-energy phase diagram of Quantum Chromodynamics (QCD) at finite baryon density remains one of the most challenging open problems in theoretical physics~\cite{Fukushima:2010bq,StephanovBook,Alford:2007xm,Buballa:2014tba}. In this regime, non-perturbative dynamics dominate, perturbative expansions break down, and Lattice QCD is restricted by the sign problem~\cite{deForcrand:2009zkb,Nagata:2021ugx}.

When a large baryonic charge is squeezed into a finite volume, as in neutron star crusts, nuclear matter self-organizes into regular crystalline structures known as \textit{nuclear pasta}, which govern transport properties in supernovae and dense stellar interiors~\cite{Ravenhall:1983uh,Hashimoto:1984pap,Caplan:2016uvu,Horowitz:2004yf,Lopez:2020zne}. While baryonic layers (\textit{lasagna phase}) and tubes (\textit{spaghetti phase}) have been extensively studied numerically~\cite{Watanabe:2003xu,Dorso:2012pc,Schutrumpf:2014vqa,Newton:2009zz} and, more recently, analytically~\cite{Canfora:2018rdz,Canfora:2020kyj,Cacciatori:2021neu,Cacciatori:2022kag}, genuine three-dimensional phases remain far more elusive. The baryonic \textit{waffle phase} (namely, periodic layers perforated by regular arrays of localized holes) poses a formidable challenge even for large-scale molecular dynamics simulations~\cite{Schneider:2014lia,Schneider:2016zyx}, particularly when isospin asymmetry and electromagnetic interactions are included. This complexity reflects its role as a bridging state between lasagna and spaghetti phases~\cite{Lopez:2020zne,Watanabe:2011yz}: unlike uniform layers and tubes with vanishing Euler characteristic ($\chi = 0$), perforated layers acquire a negative Euler characteristic ($\chi < 0$) due to transverse tunnels and bridges~\cite{Lopez:2020zne,Dorso:2012pc,Schuetrumpf:2012cj}, emerging naturally in dynamical simulations as transitional configurations between layers and tubes~\cite{Watanabe:2004tr,Alcain:2014fma}.

Although nuclear pasta is traditionally attributed to Coulomb frustration between short-range nuclear attraction and long-range electrostatic repulsion, molecular dynamics simulations show that pasta-like structures also form without electromagnetic interactions, driven solely by the internal frustration of the strong nuclear force~\cite{Lopez:2020zne}. This motivates investigating analytical pasta solutions within purely hadronic effective field theories~\cite{Cacciatori:2022kag,Schmitt:2020tac}. At first glance, the strongly interacting nature of this regime and the non-integrability of low-energy QCD in $(3+1)$ dimensions might seem to preclude analytic solutions; here we show that exact configurations can nevertheless be constructed both with and without Coulomb repulsion.

Chiral Perturbation Theory (ChPT) provides the low-energy effective description of QCD, with the $(3+1)$-dimensional $SU(2)$ Non-Linear Sigma Model (NLSM) as its leading-order action~\cite{SchererBook} (see also Refs.~\cite{MantonBook,Shuryak,ShifmanBook,BalaBook}). Historically, constructing analytic three-dimensional solitons in ChPT was hindered by the apparent failure of the Bogomolny-Prasad-Sommerfeld (BPS) formalism: because standard topological invariants such as the baryon number do not yield saturable energy bounds in the NLSM, first-order BPS techniques (central to our understanding of monopoles, instantons, and vortices~\cite{Nielsen:1973cs,Prasad:1975kr,Bogomolny:1975de,Belavin:1975fg}) were long thought to be inapplicable to low-energy QCD. Recent developments have overturned this view~\cite{BPS1, BPS2, BPS3, BPS4, BPS5}, showing that saturable BPS equations emerge directly from the ChPT field equations while preserving non-trivial topological charge.

Deriving a BPS sector in ChPT is far more than a mathematical curiosity: it reveals a remarkable energy degeneracy at leading order among distinct crystalline configurations, such as uniform layers and perforated waffles, carrying the same topological charge. We show that incorporating subleading next-to-leading order (NLO) terms in the chiral expansion~\cite{Scherer:2002tk,Carignano:2016lxe} lifts this degeneracy, separating the energies of competing nuclear pasta geometries.

In this article, we construct the first exact analytic examples of the baryonic waffle phase within ChPT. By decomposing the $SU(2)$ chiral field in Euler angles inside a finite box, we show that the second-order field equations decouple into a free longitudinal wave equation and a transverse first-order Cauchy-Riemann BPS system. The transverse profile is governed by a holomorphic superfluid wave function whose quantized vorticity determines the topological charge and generates periodic arrays of localized density minima. Furthermore, we incorporate a finite isospin chemical potential while preserving exact solvability, determine the critical electric field beyond which the effective waffle description breaks down, and demonstrate how NLO corrections lift the leading-order energy degeneracy.

\section{Chiral Perturbation Theory} \label{Sec.II}

ChPT is formulated using the $SU(2)$ NLSM. The action of the system is given by
\begin{gather} \label{I}
I(U) = \frac{f_\pi^2}{4}\int_{\mathcal{M}} d^{4}x \sqrt{-g}\,\text{Tr}\left( R_{\mu }R^{\mu }\right) + \mathcal{I}_{\text{NLO}}\ , \\ 
R_{\mu } = U^{-1}D_{\mu }U \ , \quad U(x)\in SU(2) \ , \notag 
\end{gather}
where $U(x)$ is the chiral pion field, and the covariant derivative is defined as $D_{\mu }U = \nabla _{\mu }U + \mu_I \left[t_{3},U\right] \delta _{\mu t }$, with $\mu_I$ being a finite isospin chemical potential. The $SU(2)$ generators are given by $t_{a} = i\sigma _{a}$, where $\sigma _{a}$ denotes the standard Pauli matrices. Here, $f_{\pi }$ stands for the pion decay constant. The term $\mathcal{I}_{\text{NLO}}$ represents the NLO corrections in ChPT, which will be analyzed in Sec.~\ref{Sec.VII}. 

At leading order, the variation of the action \eqref{I} with respect to $U$ yields the field equation
\begin{equation}
D_{\mu } R^{\mu } = 0 \ . \label{EqNLSM} 
\end{equation}
The associated energy-momentum tensor of the system takes the form
\begin{equation} 
T_{\mu \nu } = -\frac{f_\pi^2}{2}\text{Tr}\left[ R_{\mu }R_{\nu } - \frac{1}{2}g_{\mu \nu }R^{\alpha }R_{\alpha }\right] \ . \label{TMUNU}
\end{equation}
The topological charge, which corresponds to the baryon number in ChPT, is defined by 
\begin{equation} \label{B}
B=\frac{1}{24\pi^{2}}\int_{\Sigma} \rho_{\text{B}}\, dV\ , \qquad \rho_{\text{B}}=\epsilon^{ijk}\text{Tr}\biggl[\left( U^{-1}\partial_{i}U\right) \left( U^{-1}\partial_{j}U\right) \left( U^{-1}\partial_{k}U\right) \biggr] \ ,
\end{equation}
where the integration is performed over a spacelike hypersurface $\Sigma$. In Eq.~\eqref{B}, the indices $\{i, j, k\}$ run over the spatial coordinates.

\section{BPS equations from ChPT at leading order} \label{Sec.III}

In this section, we follow the strategy developed in Refs. ~\cite{BPS1, BPS2, BPS3, BPS4,BPS5} to construct the exact BPS waffle phase. To account for finite-volume effects, which are essential when studying waffle-shaped inhomogeneous configurations, we adopt the flat metric of a box with dimensionless spatial coordinates $x, y,$ and $z$:
\begin{equation}
ds^{2} = -dt^{2} + dx^{2} + dy^{2} + dz^{2} \ ,
\label{Minkowski}
\end{equation}
restricted to the finite domain of $x\in[0,L_x]$, $y\in[0,L_y]$, and $z\in[0,L_z]$. Here $L_x, L_y,$ and $L_z$ denote the dimensionless box lengths (in our explicit constructions below, we set $L_x = \pi$ and $L_y = L_z = 2\pi$). 
In the Euler angle parametrization, any field configuration $U(x^\mu) \in SU(2)$ can be expressed as
\begin{equation}
U = \exp\left[ t_{3}F_{1}\right] \exp\left[ t_{2}H\right] \exp\left[ t_{3}F_{2}\right] \ ,
\end{equation}
where $F_{1}(x^{\mu})$, $F_{2}(x^{\mu})$, and $H(x^{\mu})$ are the three scalar degrees of freedom of the chiral field.

Since baryonic waffles are localized predominantly along the $z$-direction, while the transverse profiles of the energy and baryon densities are governed by functions in the $(x,y)$-plane, we adopt the following ansatz for the matter field:
\begin{equation}
U(x^{\mu}) = \exp\left( F_{1}(x,y) \, t_{3} \right) \exp\left( H(t,z) \, t_{2} \right) \exp\left( F_{2}(x,y) \, t_{3} \right) \ .
\label{ansatzmagnetico1}
\end{equation}
Evaluating the full set of second-order field equations \eqref{EqNLSM} for this ansatz (for now, we consider $\mu_I=0$), the system simplifies to three equations for $H(t,z)$, $F_1(x,y)$, and $F_2(x,y)$:
\begin{align}
\sin(2H) \left( \partial_x^2 F_1 + \partial_y^2 F_1 \right) &= 0 \ , \label{equ1_full} \\
\partial_x^2 F_2 + \partial_y^2 F_2 + \cos(2H) \left( \partial_x^2 F_1 + \partial_y^2 F_1 \right) &= 0 \ , \label{equ2_full} \\
\partial_z^2 H - \partial_t^2 H + 2\sin(2H) \left( \partial_x F_1 \partial_x F_2 + \partial_y F_1 \partial_y F_2 \right) &= 0 \ . \label{equ3_full}
\end{align}
Moreover, the energy density $T_{00}$ associated with the ansatz \eqref{ansatzmagnetico1} takes the exact form
\begin{equation}
T_{00} = \frac{f_\pi^2}{2} \left[ (\partial_x F_1)^2 + (\partial_y F_1)^2 + (\partial_x F_2)^2 + (\partial_y F_2)^2 + 2\cos(2H)\left( \partial_x F_1 \partial_x F_2 + \partial_y F_1 \partial_y F_2 \right) + (\partial_z H)^2 + (\partial_t H)^2 \right] \ ,
\label{energydensity1}
\end{equation}
while the temporal component of the topological current yields the baryonic charge density:
\begin{equation}
\rho_{\text{B}} = 12 \sin(2H) \, \partial_z H \left( \partial_y F_1 \partial_x F_2 - \partial_x F_1 \partial_y F_2 \right) \ . \label{BCh1}
\end{equation}
The above expression shows, in a very neat way, the waffle-like nature of the present configurations. Indeed, the $(x,y)$-dependent factor vanishes whenever the amplitude of the effective superfluid wave function (defined below) vanishes. This allows us to construct baryonic layers with an arbitrary number of holes.

Notice that when the longitudinal profile function $H(t,z)$ satisfies the free wave equation
\begin{equation}
\square H = \left( \partial_z^2 - \partial_t^2 \right) H = 0 \ , \label{BPSw0}
\end{equation}
one is left with two coupled non-linear equations for $F_{1}(x,y)$ and $F_{2}(x,y)$. 
\textit{Quite remarkably}, the field equations admit the first-order BPS Cauchy-Riemann system:
\begin{align}
\partial_{x}F_{1} \pm \partial_{y}F_{2} &= 0 \ ,\label{BPSw1}\\
\partial_{y}F_{1} \mp \partial_{x}F_{2} &= 0 \ . \label{BPSw2}
\end{align}
Direct substitution confirms that when $H(t,z)$ satisfies Eq.~\eqref{BPSw0} and $F_i(x,y)$ obeys Eqs.~\eqref{BPSw1}--\eqref{BPSw2}, the full set of second-order field equations \eqref{equ1_full}--\eqref{equ3_full} is identically satisfied.

Since Eqs.~\eqref{BPSw1} and \eqref{BPSw2} are mathematically equivalent to the Cauchy-Riemann conditions for an effective complex superpotential $W(w)$, namely
\begin{equation}
W(w) = F_{1}(x,y) + i F_{2}(x,y) \ ,\ \ w = x + i y \ , \label{wavef1}
\end{equation}
any holomorphic (or anti-holomorphic, depending on the sign choice) function generates an exact BPS solution, where $|\partial_w W|^2 = (\partial_x F_1)^2 + (\partial_y F_1)^2$ completely dictates the two-dimensional spatial modulation of the waffle phase. To better understand its physical implications, it is convenient to express this superpotential in polar form:
\begin{equation} \label{wavef2}
W(w) = \rho \exp\left[ i\Phi \right] \ ,
\end{equation}
where $\rho = \sqrt{\left( F_{1} \right)^{2} + \left( F_{2} \right)^{2}} \ge 0$ and $
\Phi = \mathrm{Arg}(W)$. In this representation, $W(w)$ plays the role of a superfluid wave function. Consequently, $\Phi$ represents the macroscopic superfluid phase, and the topological charge discussed in the following section is directly determined by its vorticity.

\section{Topological charges and boundary conditions} \label{Sec.IV}

The first-order BPS system in Eqs. \eqref{BPSw1} and \eqref{BPSw2} can be formally justified by rewriting the energy functional as a sum of non-negative terms plus a topological boundary contribution
\begin{align} \notag
E &=  \frac{f_\pi^2}{2} \int d^{3}x \,  \Big\{ (\partial_{x}F_{1} \pm \partial_{y}F_{2})^{2} + (\partial_{y}F_{1} \mp \partial_{x}F_{2})^{2} + 2\cos(2H)\left(\partial_x F_1 \partial_x F_2 + \partial_y F_1 \partial_y F_2\right)\Big\} \\  & \quad + E_0 \mp 2\pi f_\pi^2 \int d^2x \left(\partial_{x}F_{1}\partial_{y}F_{2} - \partial_{y}F_{1}\partial_{x}F_{2}\right) \ , \label{E2}
\end{align}
where we can clearly identify the BPS equations presented in Eqs. \eqref{BPSw1} and \eqref{BPSw2}. Furthermore, the term proportional to $\cos(2H)$ vanishes since the cross-product $\partial_x F_1 \partial_x F_2 + \partial_y F_1 \partial_y F_2$ is identically zero once the BPS conditions are imposed.
The longitudinal energy contribution $E_0$ corresponds to the energy of the free scalar field $H(t,z)$. Denoting the transverse area by $A = \int dxdy$, this base energy reads:
\begin{equation*}
E_0 = \frac{A f_\pi^2}{2} \int_{0}^{2\pi} dz \left[ (\partial_t H)^2 + (\partial_z H)^2 \right] \ .
\end{equation*}
Now, the last expression in Eq.~\eqref{E2} can be expressed as a boundary term by defining the 1-form $\omega = F_{1} dF_{2}$, whose exterior derivative yields
\begin{align*} 
d\omega &= d(F_{1} dF_{2}) = (\partial_{x}F_{1}\partial_{y}F_{2} - \partial_{y}F_{1}\partial_{x}F_{2}) \, dx \wedge dy = d\left( \rho\cos\Phi \, d(\rho\sin\Phi) \right) = \rho \, d\rho \wedge d\Phi \ , 
\end{align*}
where we have used Eq.~\eqref{wavef2}. Physically, this differential form precisely captures the vorticity of the effective superfluid wave function $W(w)$. Its spatial integral yields the topological winding number, intimately linking the baryonic charge to the quantized circulation of the phase $\Phi$, as we will see below.

Returning to the energy functional in Eq.~\eqref{E2}, whenever the first-order BPS equations~\eqref{BPSw1}--\eqref{BPSw2} are satisfied, the total energy of any BPS configuration saturates the topological contribution and takes the exact form
\begin{equation} \label{bound}
E = E_{0} + 2\pi f_\pi^2 \left\vert Q \right\vert \ ,
\end{equation}
where the topological charge $Q$ is defined by integrating the vorticity over the two-dimensional transverse manifold $\mathcal{M}_2$ (or equivalently, over its boundary $\partial \mathcal{M}_2$ via Stokes' theorem):
\begin{equation}\label{eq:Q}
Q = \int_{\mathcal{M}_2} d\omega = \int_{\partial \mathcal{M}_2} \omega = \int dxdy \left(\partial_x F_1 \partial_y F_2 - \partial_y F_1 \partial_x F_2\right) \ .
\end{equation}
Now, integrating the topological charge density in Eq.~\eqref{BCh1} over the finite volume, the total baryonic charge becomes
\begin{equation}
B = -\frac{Q}{2\pi^2} \int_{H(0)}^{H(2\pi)} \sin(2H) dH = \frac{Q}{4\pi^2} \Big[ \cos(2H(2\pi)) - \cos(2H(0)) \Big] \ . \label{B_charge_Q}
\end{equation}
For the configuration to carry a non-zero integer baryonic charge $B \in \mathbb{Z}$, the profile $H(t,z)$ must satisfy the following boundary conditions:
\begin{equation}
H(0) = 0 \ , \qquad H(2\pi) = \frac{(2k + 1)\pi}{2} \ , \quad k \in \mathbb{Z} \ . \label{H_boundaries}
\end{equation}
Consequently, the baryon number can be expressed in terms of the vorticity as
\begin{equation}\label{B(Q)}
B = -\frac{Q}{2\pi^2} \ .
\end{equation}
The boundary conditions in Eq.~\eqref{H_boundaries} that yield a non-vanishing baryon number are not those demanded by strict periodicity of the chiral field $U$ along the $z$-direction (which would instead require $H(2\pi) = H(0) + n\pi$ with $n \in \mathbb{Z}$).\footnote{From another point of view, boundary conditions of the form~\eqref{H_boundaries} are well established in QCD and chiral effective field theories, where they correspond to twisted boundary conditions~\cite{Bedaque:2004kc,Sachrajda:2004mi,Cherman:2013yfa}. Under a discrete chiral or isospin twist between adjacent layers, the interval $z \in [0, 2\pi]$ can alternatively be viewed as a single unit cell carrying non-trivial topological charge within a multi-cell periodic lattice.} Consequently, our solution describes a single baryonic waffle layer confined in a finite volume, with Eq.~\eqref{H_boundaries} delimiting the finite thickness $L_z=2 \pi$ of the waffle along the $z$-direction.

\section{The effects of the isospin chemical potential} \label{Sec.V}

In this section, we analyze the impact of a finite isospin chemical potential $\mu_I$ on the baryonic waffle phase. This chemical potential is introduced by replacing standard partial derivatives with the gauge-covariant derivative $D_{\mu}U = \partial_{\mu}U + \mu_I \left[ t_{3}, U \right] \delta_{\mu t}$; remarkably, this preserves the exact solvability of the BPS sector. Considering the static ansatz
\begin{equation}
U(x^{\mu}) = \exp\left( F_{1}(x,y) \, t_{3} \right) \exp\left( H(z) \, t_{2} \right) \exp\left( F_{2}(x,y) \, t_{3} \right) \ , \label{Chemical1} 
\end{equation}
the field equations with isospin chemical potential simplify to
\begin{align}
\sin(2H) \left( \partial_x^2 F_1 + \partial_y^2 F_1 \right) &= 0 \ , \label{EqChem1} \\
\partial_x^2 F_2 + \partial_y^2 F_2 + \cos(2H) \left( \partial_x^2 F_1 + \partial_y^2 F_1 \right) &= 0 \ , \label{EqChem2} \\
H'' + 2\mu_I^2 \sin(2H) - 2\sin(2H) \left( \partial_x F_1 \partial_x F_2 + \partial_y F_1 \partial_y F_2 \right) &= 0 \ . \label{EqChem3}
\end{align}
When $F_1(x,y)$ and $F_2(x,y)$ satisfy the BPS Cauchy-Riemann conditions in Eqs. \eqref{BPSw1}--\eqref{BPSw2}, the inner product $\partial_x F_1 \partial_x F_2 + \partial_y F_1 \partial_y F_2$ vanishes identically, and both Laplacians $\nabla^2 F_1$ and $\nabla^2 F_2$ vanish. Consequently, the first-order BPS equations for $F_1$ and $F_2$ remain undeformed by the presence of the chemical potential.

The primary effect of the isospin chemical potential is to modify the differential equation for the longitudinal profile function $H(z)$, which reduces to the non-linear sine-Gordon equation:
\begin{equation}
H'' + 2\mu_I^2 \sin(2H) = 0 \ . \label{EqH_SineGordon}
\end{equation}
Eq.~\eqref{EqH_SineGordon} admits exact analytical solutions in terms of Jacobi elliptic functions:
\begin{equation}
\sin (H) = \text{sn}\left( \frac{2\mu_I}{k} z \, | \, k^2 \right) \ ,
\end{equation}
where $k \in (0,1)$ is the elliptic modulus. Imposing the waffle boundary conditions $H(0) = 0$ and $H(L_z) = \pi/2$ fixes $k$ through the relation $2\mu_I L_z = k\,K(k^2)$, where $K(k^2)$ is the complete elliptic integral of the first kind.
This relation shows how the internal structure of the waffle changes with $\mu_I$. For a small isospin chemical potential ($\mu_I L_z \ll 1$, or $k \to 0$), we have $K(k^2) \to \pi/2$ and $\text{sn}(u\vert{}k^2) \to \sin u$, with $u = 2\mu_I z/k$. This smoothly recovers the linear profile $H(z) \approx \pi z/(2L_z)$, where the baryon charge is spread evenly across the layer. For a large isospin chemical potential ($\mu_I L_z \gg 1$, or $k \to 1$), the profile turns into a sharp kink, $\sin H(z) \approx \tanh(2\mu_I z)$. 

From the formal viewpoint, a large $\mu_I$ does not destroy the waffle. Instead, it squeezes the jump from $H = 0$ to $H = \pi/2$ into a thin wall near $z = 0$ whose thickness shrinks inversely with $\mu_I$, leaving $H(z) \approx \pi/2$ across the rest of the layer. As a result, the baryon charge is packed into a much thinner region with a higher density peak, while the charged pion field stays at its maximum amplitude inside the layer to hold the large isospin charge. On the other hand, if the thickness of the waffle were smaller than $1\text{ fm}$, the energy scale of the gradients of the chiral field would lie beyond the range of validity of ChPT. Thus, one can define a critical isospin chemical potential as the value at which the waffle thickness falls below $1\text{ fm}$. Furthermore, the BPS structure of Eq.~\eqref{bound} remains intact, with $\mu_I$ entering the total energy only through $E_0$.

\section{Waffles in an external electric field}  \label{Sec.VI}

To study the effects of Coulomb repulsion on the baryonic waffle (which describes Coulomb frustration), we minimally couple the $SU(2)$ NLSM to an external constant electric field $A_\mu$ through the covariant derivative $D_\mu U = \nabla_\mu U + A_\mu [t_3, U]$. Such an external field takes into account both the presence of other layers and the Coulomb repulsion within different parts of the same layer under investigation. Let us consider a linear electrostatic potential of the form
\begin{equation}
A_\mu = (e z, 0, 0, 0) \ , \label{A_electric}
\end{equation}
which generates a uniform, constant electric field directed along the $z$-axis.
For static longitudinal profiles $H = H(z)$, the transverse fields $F_1(x,y)$ and $F_2(x,y)$ still satisfy the first-order BPS Cauchy-Riemann system in Eqs.~\eqref{BPSw1}--\eqref{BPSw2}. Substituting the ansatz \eqref{ansatzmagnetico1} together with the potential \eqref{A_electric} into the gauged field equations, the system decouples and reduces to a single differential equation:
\begin{equation}
\partial_z^2 H + 2e^2 z^2 \sin(2H) = 0 \ . \label{EqH_electric}
\end{equation}
This exact reduction provides a crucial consistency test: can the analytical nuclear waffle resist the Coulomb repulsion? A negative answer would severely restrict the applicability of the present framework, whereas stability within the regime of validity of ChPT confirms that these solutions capture the genuine physical properties of the waffle phase.

Thanks to the explicit field equations mentioned above, we can analyze the deformation of the longitudinal profile caused by the external field itself. Eq.~\eqref{EqH_electric} follows from minimizing the one-dimensional functional
\begin{equation}
J[H] = \int_0^{L_z} dz \left[ \frac{1}{2}\left(\partial_z H\right)^2 - 2e^2 z^2 \sin^2 H \right] \ , \label{J_functional}
\end{equation}
with fixed endpoints $H(0) = 0$ and $H(L_z) = \pi/2$. Because $J[H]$ is bounded from below and coercive, standard variational arguments guarantee a global minimizer for any finite $e$. Inside $(0, L_z)$, this minimizer obeys $0 < H(z) < \pi/2$, which gives $\partial_z^2 H = -2e^2 z^2 \sin(2H) < 0$. Since $H(z)$ is strictly concave and reaches its maximum at $z = L_z$, it increases monotonically across the entire slab ($\partial_z H > 0$). Thus, smooth waffle profiles exist for all finite $e$, meaning Coulomb repulsion alone cannot destroy the waffle at leading order. However, because stronger electric fields progressively compress the layer, an effective critical field $e_c$ arises once the waffle thickness falls below $1\text{ fm}$, where ChPT loses validity.

\section{Subleading terms and degeneracy}  \label{Sec.VII}

We now discuss a central physical consequence of our analysis that highlights the essential role of subleading terms in ChPT for describing the full nuclear pasta phase: at leading order, the nuclear waffle and lasagna configurations are degenerate in energy for a fixed baryon charge, and this degeneracy is lifted only when next-to-leading order corrections are included. Moreover, requiring agreement with numerical simulations of nuclear pasta allows us to place bounds on the subleading coupling constants of ChPT. Following Refs.~\cite{Gasser:1983yg,Scherer:2002tk}, we consider
\begin{eqnarray} \label{INLO}
 &&\mathcal{I}_{\text{NLO}}=\int d^4x\sqrt{-g} \biggl(l_1(\text{Tr}[R_\mu R^\mu])^2 +l_2\text{Tr}[R_\mu R_\nu]\text{Tr}[R^\mu R^\nu]+l_3\text{Tr}[R_\mu R^\mu R_\nu R^\nu]-l_4\text{Tr}[R_\mu R^\mu ] \text{Tr}[\chi U^\dagger+\chi^\dagger U] \\
 &&+l_5\text{Tr}[D_\mu U(D^\mu U)^\dagger(\chi U^\dagger+\chi^\dagger U)]+l_6(\text{Tr}[\chi U^\dagger+\chi^\dagger U])^2+l_7(\text{Tr}[\chi U^\dagger-\chi^\dagger U])^2 +l_8\text{Tr}[U\chi^\dagger U\chi^\dagger+\chi U^\dagger\chi U^\dagger] +   l_9\text{Tr}[\chi\chi^\dagger]\biggl) \ ,  \notag
\end{eqnarray}
with $\chi=m_\pi^2 \mathds{1}_{2\times 2}$. 
To explicitly show the role that these terms play in these configurations, we take as a starting point the static case $H(t,z) = H(z)$ in the presence of a chemical potential $\mu_I$, introduced in Sec.~\ref{Sec.V}. These NLO terms will be treated as perturbations around the leading-order solution, including the contributions proportional to $m_\pi$ (which is around two orders of magnitude smaller than the leading term). Given the structure of our ansatz, several terms in Eq.~\eqref{INLO} enter the energy on the same footing, so it is convenient to redefine the coupling constants $l_i$ as
$l_3 \to c_1 - 2l_1$, $l_2 \to c_2/2$, $l_5 \to c_3 - 2l_4$, $l_6 \to \frac{1}{2}(c_4 - l_8)$ and $l_9 \to c_5 + 2l_8 $.

Now, if we consider only the terms independent of $m_\pi$, the energy density associated with the full theory defined in Eq.~\eqref{I} can be written as
\begin{align}
T_{00}^{(\text{Full})} &= \left(\frac{f_\pi^2}{2}-16 c_1 \mu_I^2 \sin^2 H\right)\left(H'\right)^2 + 2 f_\pi^2 \mu_I^2 \sin^2 H - 2(c_1+c_2)\left(H'\right)^4 + 96\mu_I^4(c_1+c_2) \sin^4 H \notag \\
&\quad + \left((\partial_x F_2)^2+(\partial_y F_2)^2\right) \left(f_\pi^2 - 16 \mu_I^2 (2 c_1+c_2-c_2\cos(2H))\sin^2 H - 8c_1\left(H'\right)^2\right) \notag \\ 
&\quad - 2 \left((\partial_x F_2)^2+(\partial_y F_2)^2\right)^2 \left(4c_1+3 c_2+c_2 \cos(4 H)\right) \label{eq:T00Full} \\
&= \varepsilon_0(z) + \left((\partial_x F_2)^2+(\partial_y F_2)^2\right)\varepsilon_1(z) + \left((\partial_x F_2)^2+(\partial_y F_2)^2\right)^2\varepsilon_2(z) \ . \label{eq:T00Full2}
\end{align}

From Eq.~\eqref{eq:T00Full2} we see that only the last two terms depend explicitly on the transverse coordinates $x$ and $y$, and only through the combination $\rho_0=(\partial_x F_2)^2+(\partial_y F_2)^2$ and its square.
After spatial integration, we have
\begin{eqnarray}\label{Efull}
 E^{(\text{Full})}= L_x L_y\int \varepsilon_0 dz+Q\int \varepsilon_1 dz+\int \rho_0^2\ dx dy\cdot\int \varepsilon_2 dz \ ,
\end{eqnarray}
using Eq.~\eqref{eq:Q} and imposing the BPS equations in Eqs. \eqref{BPSw1}--\eqref{BPSw2}.

Results in the literature position the waffle phase as an intermediate phase between the nuclear spaghetti phase and the nuclear lasagna phase \cite{Schneider:2014lia,Schneider:2016zyx}. The latter can be obtained as a special case of our ansatz when the nonlinear contributions to the superpotential (which will generate the ``holes'' in the baryon density of the waffle) are zero, leading to a configuration that is only modulated in the $z$ direction by the $H$ profile, defining the layers.

In order to compare these two phases, we analyze the energy difference $\Delta E_{\text{L-W}}=E^{(\text{Full})}_{\text{Lasagna}}-E^{(\text{Full})}_{\text{Waffle}}$ between two configurations sharing the same modulation along $z$, that is, the same $H$ profile and having the same baryonic charge, $B_{\text{lasagna}}=B_{\text{waffle}}$, that implies, $Q_{\text{lasagna}}=Q_{\text{waffle}}$. 
Then, the only nonzero contribution to $\Delta E_{\text{L-W}}$ will come from the last term in Eq.~\eqref{Efull}.

Notably, when $l_i=0$, we have that $c_1=c_2=0$, which yields $\varepsilon_2=0$ and hence $\Delta E_{\text{L-W}}=0$, reflecting the leading-order energy degeneracy among distinct crystalline configurations with the same topological charge. This highlights just how crucial next-to-leading order terms are when distinguishing between the different phases described by our setup. Thus, our construction clearly shows that  next-to-leading order terms are required for compatibility between ChPT and quantum molecular dynamics simulations \cite{Caplan:2016uvu,Horowitz:2004yf}. This will impose novel bounds on the effective coupling constants $l_i$. 

The effect of the nonlinear terms in the superpotential is amplified when the pion mass-related energy contributions are taken into account.

\begin{figure}[t]
\centering
\includegraphics[width=0.35\columnwidth]{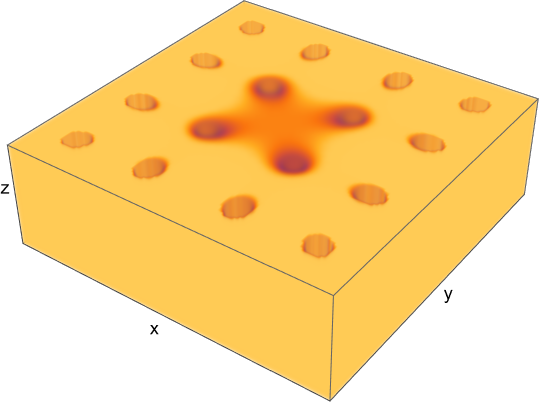}
\includegraphics[width=0.35\columnwidth]{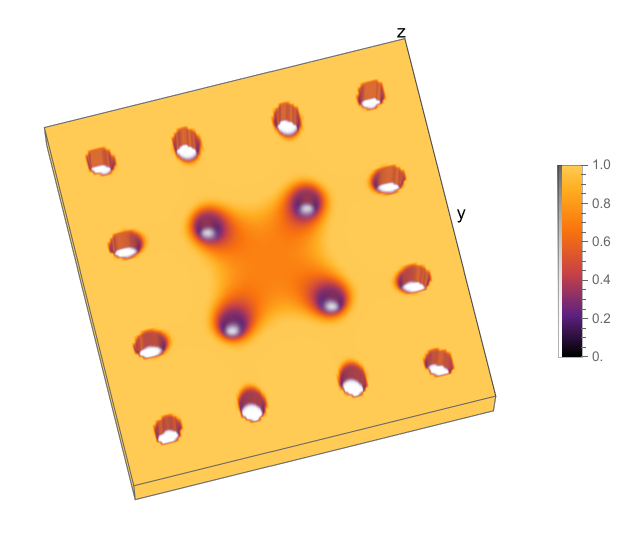}
\caption{Rescaled energy density $T_{00} - 2f_\pi^2\mu_I^2/m$ for $H(z) = \mathrm{am}(2\mu_I z/\sqrt{m}\mid m)$ and $W'(w)$ as in Eq.~\eqref{Wp}, with $f_\pi = 1$, $\mu_I = 1.2$, $m = 0.6$, $x,y \in [-3K(1/2), 3K(1/2)]$, and $z \in [0, \sqrt{m}K(m)/(2\mu_I)]$. The zeros of $W'(w)$ form a $4\times 4$ array of holes perforating the layer.}
\label{fig:waffle}
\end{figure}

Finally, we provide an example of an explicit waffle configuration in which the superpotential is obtained through
\begin{eqnarray}\label{Wp}
    W'(w)=b_w\prod_{j=1}^{N}(w-w_j)^{s_j} \ ,
\end{eqnarray}

where $N$ fixes the number of zeros in the topological charge density (as well as the minima of the energy density), $w_j$ define each position as $(x_j,y_j)=(\Re{[w_j]},\Im{[w_j]})$, $s_j$ controls the ``size'' of these zeros and, finally, $b_w$ normalizes the topological charge of the waffle. Fig.~\ref{fig:waffle} shows the energy density for the case with $N=16$. The topological density will share the same ``hole'' structure.

\section{Conclusions and perspectives}  \label{Sec.VIII}

We have constructed the first exact analytical solutions describing the baryonic waffle phase in $(3+1)$-dimensional ChPT. Using an Euler-angle parametrization of the $SU(2)$ chiral field, the field equations decouple into a longitudinal profile equation and a transverse first-order BPS Cauchy-Riemann system. The transverse profile is governed by a holomorphic superfluid wave function whose quantized vorticity fixes the baryon charge, generating periodic layers perforated by regular arrays of localized density minima. Exact solvability persists under a finite isospin chemical potential and a uniform electric field, defining the critical scales where the low-energy effective description breaks down. Meanwhile, next-to-leading order corrections lift the waffle-lasagna energy degeneracy. As the next-to-leading order and mass terms are at least two orders of magnitude smaller than the leading term, it is possible to use the moduli space description \cite{Manton:1981mp,Gibbons:1995yw} in which the subleading terms generate a potential for the moduli (namely, the position and size of each hole), and the minimization of this effective potential in the moduli space will fix them. A detailed analysis of the resulting phase competition between spaghetti-waffle-lasagna phases as a function of baryon density, mirroring the morphological transitions observed in neutron star simulations, is left for future work. Altogether, these results provide a controlled analytical framework for studying complex nuclear pasta geometries with chemical potentials and electromagnetic fields across the full low-energy sector of QCD, with broad applications to extreme matter and astrophysics.

\acknowledgments

F.C. has been funded by FONDECYT Grant No. 1240048 and by Grant ANID EXPLORACI\'ON 13250014. M. L. has been funded
by FONDECYT Iniciaci\'on No. 11241079. A. V.
has been funded by FONDECYT Iniciaci\'on No. 11261883.

\end{document}